\documentclass[aps,showpacs,showkeys,amsmath,amssymb,pra,reprint,superscriptaddress,lengthcheck]{revtex4-1}

\usepackage{graphicx}
\usepackage{dcolumn}
\usepackage{bm}
\usepackage{color}
\usepackage{amsmath}
\usepackage{amssymb}
\usepackage{gensymb}
\usepackage{slashed}
\usepackage{soul}
\usepackage{hyperref}
\hypersetup{colorlinks=true,
            linkcolor=blue,
            urlcolor=blue,
            citecolor=blue}

\definecolor{aogreen}{rgb}{0.0, 0.5, 0.0}
\definecolor{RiaanGreen}{RGB}{45,119,0}

\definecolor{revisedcolor}{RGB}{0,100,20}

\definecolor{Bcolor}{RGB}{10,200,10}
\definecolor{Jcolor}{RGB}{20,20,200}
\definecolor{Ccolor}{RGB}{200,20,20}
\definecolor{Qcolor}{RGB}{50,200,200}

\begin{document}
@article{Skyrme/RSPA:1961,
    author = {Skyrme, T. H. R.},
    title = {A non-linear field theory},
    journal = {Proc. R. Soc. A: Math. Phys. Eng. Sci.},
    volume = {260},
    number = {1300},
    pages = {127-138},
    year = {1961},
    month = {02},
    abstract = {},
    issn = {0080-4630},
    doi = {10.1098/rspa.1961.0018},
    url = {https://doi.org/10.1098/rspa.1961.0018},
    eprint = {https://royalsocietypublishing.org/rspa/article-pdf/260/1300/127/52613/rspa.1961.0018.pdf},
}

@article{AlKhawaja/Nat:2001,
author={Al Khawaja, Usama
and Stoof, Henk},
title={Skyrmions in a ferromagnetic Bose--Einstein condensate},
journal={Nature},
year={2001},
month={Jun},
day={01},
volume={411},
number={6840},
pages={918-920},
abstract={},
issn={1476-4687},
doi={10.1038/35082010},
url={https://doi.org/10.1038/35082010}
}

@article{Back/JoP:2020,
doi = {10.1088/1361-6463/ab8418},
url = {https://doi.org/10.1088/1361-6463/ab8418},
year = {2020},
month = {jun},
publisher = {IOP Publishing},
volume = {53},
number = {36},
pages = {363001},
author = {Back, C and Cros, V and Ebert, H and Everschor-Sitte, K and Fert, A and Garst, M and Ma, Tianping and Mankovsky, S and Monchesky, T L and Mostovoy, M and Nagaosa, N and Parkin, S S P and Pfleiderer, C and Reyren, N and Rosch, A and Taguchi, Y and Tokura, Y and von Bergmann, K and Zang, Jiadong},
title = {The 2020 skyrmionics roadmap},
journal = {J. Phys. D: Appl. Phys.},
abstract = {}
}

@book{rho:2016,
  title={The multifaceted skyrmion},
  author={Rho, Mannque and Zahed, Ismail},
  year={2016},
  publisher={World Scientific}
}

@article{Gao/PRA:2020,
  title = {Paraxial skyrmionic beams},
  author = {Gao, Sijia and Speirits, Fiona C. and Castellucci, Francesco and Franke-Arnold, Sonja and Barnett, Stephen M. and G{\"o}tte, J{\"o}rg B.},
  journal = {Phys. Rev. A},
  volume = {102},
  issue = {5},
  pages = {053513},
  numpages = {6},
  year = {2020},
  month = {Nov},
  publisher = {American Physical Society},
  doi = {10.1103/PhysRevA.102.053513},
  url = {https://link.aps.org/doi/10.1103/PhysRevA.102.053513}
}

@article{Wang/PRA:2026,
  title = {Storage and retrieval of optical skyrmions with topological characteristics},
  author = {Wang, Jinwen and Yang, Xin and Chen, Yun and Ye, Zhujun and Zeng, Xinji and Zhou, Yongkun and Zhang, Shuya and Cisowski, Claire Marie and Wang, Chengyuan and Inoue, Katsuya and Shen, Yijie and Franke-Arnold, Sonja and Gao, Hong},
  journal = {Phys. Rev. A},
  volume = {113},
  issue = {4},
  pages = {043528},
  numpages = {13},
  year = {2026},
  month = {Apr},
  publisher = {American Physical Society},
  doi = {10.1103/44mz-k83h},
  url = {https://link.aps.org/doi/10.1103/44mz-k83h}
}

@article{Amy/LPR:2023,
author = {McWilliam, Amy and Cisowski, Claire M. and Ye, Zhujun and Speirits, Fiona C. and Götte, Jörg B. and Barnett, Stephen M. and Franke-Arnold, Sonja},
title = {Topological Approach of Characterizing Optical Skyrmions and Multi-Skyrmions},
journal = {Laser Photonics Rev.},
volume = {17},
number = {9},
pages = {2300155},
keywords = {optical skyrmions, orbital angular momentum, skyrmions, topology, vector beams},
doi = {https://doi.org/10.1002/lpor.202300155},
url = {https://onlinelibrary.wiley.com/doi/abs/10.1002/lpor.202300155},
eprint = {https://onlinelibrary.wiley.com/doi/pdf/10.1002/lpor.202300155},
abstract = {},
year = {2023}
}

@article{Shen/NP:2024,
author={Shen, Yijie
and Zhang, Qiang
and Shi, Peng
and Du, Luping
and Yuan, Xiaocong
and Zayats, Anatoly V.},
title={Optical skyrmions and other topological quasiparticles of light},
journal={Nat. Photonics},
year={2024},
month={Jan},
day={01},
volume={18},
number={1},
pages={15-25},
abstract={},
issn={1749-4893},
doi={10.1038/s41566-023-01325-7},
url={https://doi.org/10.1038/s41566-023-01325-7}
}

@article{Peters/SA:2026,
doi={10.1126/sciadv.aee2671},
author = {Cade Peters  and Vagharshak Hakobyan  and Alice Drozdov  and Etienne Brasselet  and Mitchell Cox  and Andrew Forbes },
title = {Topological robustness of optical skyrmions through a real-world free-space link},
journal = {Sci. Adv.},
volume = {12},
number = {33},
pages = {eaee2671},
year = {2026},
doi = {10.1126/sciadv.aee2671},
URL = {https://www.science.org/doi/abs/10.1126/sciadv.aee2671},
eprint = {https://www.science.org/doi/pdf/10.1126/sciadv.aee2671},
abstract = {}}

@article{Wang/LSA:2024,
author={Wang, An Aloysius and Zhao, Zimo and Ma, Yifei and Cai, Yuxi and Zhang, Runchen and Shang, Xiaoyi and Zhang, Yunqi and Qin, Ji and Pong, Zhi-Kai and Marozs{\'a}k, T{\'a}d{\'e} and Chen, Binguo
and He, Honghui and Luo, Lin and Booth, Martin J. and Elston, Steve J. and Morris, Stephen M. and He, Chao},
title={Topological protection of optical skyrmions through complex media},
journal={Light Sci. Appl.},
year={2024},
month={Nov},
day={22},
volume={13},
number={1},
pages={314},
abstract={},
issn={2047-7538},
doi={10.1038/s41377-024-01659-z},
url={https://doi.org/10.1038/s41377-024-01659-z}
}

@article{Anton/PRA:2023,
  title = {Interaction of twisted light with a trapped atom: Interplay between electronic and motional degrees of freedom},
  author = {Peshkov, A. A. and Bidasyuk, Y. M. and Lange, R. and Huntemann, N. and Peik, E. and Surzhykov, A.},
  journal = {Phys. Rev. A},
  volume = {107},
  issue = {2},
  pages = {023106},
  numpages = {11},
  year = {2023},
  month = {Feb},
  publisher = {American Physical Society},
  doi = {10.1103/PhysRevA.107.023106},
  url = {https://link.aps.org/doi/10.1103/PhysRevA.107.023106}
}

@article{Peters/AdP:2026,
author = {Cade Peters and Nilo Mata-Cervera and Pedro Ornelas and Robert Warmbier and Yijie Shen and Andrew Forbes},
title = {{Extracting topological features of skyrmionic light: a tutorial}},
volume = {8},
journal = {Adv. Photonics},
number = {2},
publisher = {SPIE},
pages = {023001},
keywords = {},
year = {2026},
doi = {10.1117/1.AP.8.2.023001},
URL = {https://doi.org/10.1117/1.AP.8.2.023001}
}

@book{johnson:2007,
  title={Atomic structure theory: lectures on atomic physics},
  author={Johnson, Walter R},
  year={2007},
  publisher={Springer}
}

@book{blum:2012,
  title={Density matrix theory and applications},
  author={Blum, Karl},
  year={2012},
  publisher={Springer Science \& Business Media}
}

@article{Tremblay/PRA:1990,
  title = {Optical pumping with two finite linewidth lasers},
  author = {Tremblay, P. and Jacques, C.},
  journal = {Phys. Rev. A},
  volume = {41},
  issue = {9},
  pages = {4989--4999},
  numpages = {0},
  year = {1990},
  month = {May},
  publisher = {American Physical Society},
  doi = {10.1103/PhysRevA.41.4989},
  url = {https://link.aps.org/doi/10.1103/PhysRevA.41.4989}
}

@article{Ramakrishna/PRA:2024,
  title = {Interaction of vector light beams with atoms exposed to a time-dependent magnetic field},
  author = {Ramakrishna, S. and Schmidt, R. P. and Peshkov, A. A. and Franke-Arnold, S. and Surzhykov, A. and Fritzsche, S.},
  journal = {Phys. Rev. A},
  volume = {110},
  issue = {4},
  pages = {043101},
  numpages = {10},
  year = {2024},
  month = {Oct},
  publisher = {American Physical Society},
  doi = {10.1103/PhysRevA.110.043101},
  url = {https://link.aps.org/doi/10.1103/PhysRevA.110.043101}
}

@article{Rubinsztein-Dunlop/JO:2017,
doi = {10.1088/2040-8978/19/1/013001},
url = {https://dx.doi.org/10.1088/2040-8978/19/1/013001},
year = {2017},
month = {nov},
publisher = {IOP Publishing},
volume = {19},
number = {1},
pages = {013001},
author = {Halina Rubinsztein-Dunlop and Andrew Forbes and M V Berry and M R Dennis and David L Andrews and Masud Mansuripur and Cornelia Denz and Christina Alpmann and Peter Banzer and Thomas Bauer and Ebrahim Karimi and Lorenzo Marrucci and Miles Padgett and Monika Ritsch-Marte and Natalia M Litchinitser and Nicholas P Bigelow and C Rosales-Guzmán and A Belmonte and J P Torres and Tyler W Neely and Mark Baker and Reuven Gordon and Alexander B Stilgoe and Jacquiline Romero and Andrew G White and Robert Fickler and Alan E Willner and Guodong Xie and Benjamin McMorran and Andrew M Weiner},
title = {Roadmap on structured light},
journal = {J. Opt.},
}

@book{Gbur:2017,
  title={Singular optics},
  author={Gbur, Gregory J},
  year={2017},
  publisher={CRC press}
}

@article{Castellucci/PRL:2021,
  title = {Atomic Compass: Detecting 3D Magnetic Field Alignment with Vector Vortex Light},
  author = {Castellucci, Francesco and Clark, Thomas W. and Selyem, Adam and Wang, Jinwen and Franke-Arnold, Sonja},
  journal = {Phys. Rev. Lett.},
  volume = {127},
  issue = {23},
  pages = {233202},
  numpages = {6},
  year = {2021},
  month = {Nov},
  publisher = {American Physical Society},
  doi = {10.1103/PhysRevLett.127.233202},
  url = {https://link.aps.org/doi/10.1103/PhysRevLett.127.233202}
}

@article{Qiu/PR:2021,
author = {Shuwei Qiu and Jinwen Wang and Francesco Castellucci and Mingtao Cao and Shougang Zhang and Thomas W. Clark and Sonja Franke-Arnold and Hong Gao and Fuli Li},
journal = {Photon. Res.},
keywords = {CCD cameras; Cylindrical vector beams; Nitrogen vacancy centers; Optical fields; Tunable diode lasers; Vector beams},
number = {12},
pages = {2325--2331},
publisher = {Optica Publishing Group},
title = {Visualization of magnetic fields with cylindrical vector beams in a warm atomic vapor},
volume = {9},
month = {Dec},
year = {2021},
url = {https://opg.optica.org/prj/abstract.cfm?URI=prj-9-12-2325},
doi = {10.1364/PRJ.418522},
}

@article{Sun/OE:23,
author = {Yujie Sun and Zhaoying Wang},
journal = {Opt. Express},
keywords = {Distributed feedback lasers; Light transmission; Optical fields; Spatial light modulators; Structured light; Vector beams},
number = {10},
pages = {15409--15422},
publisher = {Optica Publishing Group},
title = {Optically polarized selective transmission of a fractional vector vortex beam by the polarized atoms with external magnetic fields},
volume = {31},
month = {May},
year = {2023},
url = {https://opg.optica.org/oe/abstract.cfm?URI=oe-31-10-15409},
doi = {10.1364/OE.487426},
abstract = {},
}

@article{Cai/LPR:24,
author = {Cai, Guoan and Tian, Ke and Wang, Zhaoying},
title = {Thermal Atomic Compass Based on Radially Polarized Beam},
journal = {Laser \& Photonics Reviews},
volume = {18},
number = {11},
pages = {2400465},
keywords = {polarization selection absorption, radially polarized beam, thermal atomic compass},
doi = {https://doi.org/10.1002/lpor.202400465},
url = {https://onlinelibrary.wiley.com/doi/abs/10.1002/lpor.202400465},
abstract = {Abstract The relationship between the magnetic field direction and the spatial intensity distribution of a radially polarized light passing through a polarized thermal atom ensemble is investigated, which is intuitively presented in a polarization selection absorption effect of thermal atoms. The radially polarized light has a spatial axisymmetric polarization structure, which is set as the probe beam. If the direction of the applied magnetic field is transformed, the absorption of the alignment atomic system to special polarization components of the probe light is changed, resulting in a different absorption ratio. This allows the 3D vector direction of the magnetic field to be inferred by using only the absorption ratio and the projection coefficient of the transmission intensity pattern. Based on this, this work provides a compass based on a thermal atom system, demonstrating a new method for measuring the magnetic field direction in space.},
year = {2024}
}

@article{Jones/AJP:16,
    author = {Jones, Joshua A. and D’Addario, Anthony J. and Rojec, Brett L. and Milione, G. and Galvez, Enrique J.},
    title = {The Poincaré-sphere approach to polarization: Formalism and new labs with Poincaré beams},
    journal = {American Journal of Physics},
    volume = {84},
    number = {11},
    pages = {822-835},
    year = {2016},
    month = {11},
    abstract = {We present a geometric-analytic introductory treatment of polarization based on the circular polarization basis, which connects directly to the Poincaré sphere. This treatment enables a more intuitive way to arrive at the polarization ellipse from the components of the field. We also present an advanced optics lab that uses Poincaré beams, which have a polarization that is spatially variable. The physics of this lab can reinforce understanding of all states of polarization, and in particular, elliptical polarization. In addition, it exposes students to Laguerre-Gauss modes, the spatial modes used in creating Poincaré beams, which have unique physical properties. In performing this lab, students gain experience in experimental optics, such as aligning and calibrating optical components, using and programming a spatial light modulator, building an interferometer, and performing polarimetry measurements. We present the apparatus for doing the experiments, detailed alignment instructions, and lower-cost alternatives.},
    issn = {0002-9505},
    doi = {10.1119/1.4960468},
    url = {https://doi.org/10.1119/1.4960468},
}

@article{Li/JAP:19,
    author = {Li, Delin and Feng, Shaotong and Nie, Shouping and Chang, Chenliang and Ma, Jun and Yuan, Caojin},
    title = {Generation of arbitrary perfect Poincaré beams},
    journal = {Journal of Applied Physics},
    volume = {125},
    number = {7},
    pages = {073105},
    year = {2019},
    month = {02},
    abstract = {},
    issn = {0021-8979},
    doi = {10.1063/1.5079850},
    url = {https://doi.org/10.1063/1.5079850},
}

@article{Beckley/OE:10,
author = {Amber M. Beckley and Thomas G. Brown and Miguel A. Alonso},
journal = {Opt. Express},
keywords = {Birefringence; Polarization; Azimuthally polarized beams; Cylindrical vector beams; Graded index fibers; Light beams; Optical fields; Step index fibers},
number = {10},
pages = {10777--10785},
publisher = {Optica Publishing Group},
title = {Full Poincar\'{e} beams},
volume = {18},
month = {May},
year = {2010},
url = {https://opg.optica.org/oe/abstract.cfm?URI=oe-18-10-10777},
doi = {10.1364/OE.18.010777},
abstract = {},
}

@article{Tian/PR:24,
author = {Ke Tian and Weifeng Ding and Zhaoying Wang},
journal = {Photon. Res.},
keywords = {Azimuthally polarized beams; Circular polarization; Optical tweezers; Spatial light modulators; Tunable diode lasers; Vector beams},
number = {5},
pages = {1093--1097},
publisher = {Optica Publishing Group},
title = {Dead-zone-free atomic magnetometer based on hybrid Poincar\&\#x00E9; beams},
volume = {12},
month = {May},
year = {2024},
url = {https://opg.optica.org/prj/abstract.cfm?URI=prj-12-5-1093},
doi = {10.1364/PRJ.519409},
abstract = {}
}

@article{Zhao/OLT:23,
title = {High-sensitivity pump–probe atomic magnetometer based on single fiber-coupled},
journal = {Optics \& Laser Technology},
volume = {159},
pages = {109025},
year = {2023},
issn = {0030-3992},
doi = {https://doi.org/10.1016/j.optlastec.2022.109025},
url = {https://www.sciencedirect.com/science/article/pii/S0030399222011719},
author = {Binbin Zhao and Junjian Tang and Hongying Yang and Lin Li and Yaohua Zhang and Ying Liu and Yueyang Zhai},
keywords = {Spin-exchange relaxation-free, Optical-fiber coupling, Triaxial magnetic compensation, Atomic magnetometer},
abstract = {}
}

@article{Shah/NP:07,
author={Shah, Vishal
and Knappe, Svenja
and Schwindt, Peter D. D.
and Kitching, John},
title={Subpicotesla atomic magnetometry with a microfabricated vapour cell},
journal={Nature Photonics},
year={2007},
month={Nov},
day={01},
volume={1},
number={11},
pages={649-652},
abstract={},
issn={1749-4893},
doi={10.1038/nphoton.2007.201},
url={https://doi.org/10.1038/nphoton.2007.201}
}

@article{Savukov/S:16,
AUTHOR = {Savukov, Igor and Boshier, Malcolm G.},
TITLE = {A High-Sensitivity Tunable Two-Beam Fiber-Coupled High-Density Magnetometer with Laser Heating},
JOURNAL = {Sensors},
VOLUME = {16},
YEAR = {2016},
NUMBER = {10},
ARTICLE-NUMBER = {1691},
URL = {https://www.mdpi.com/1424-8220/16/10/1691},
PubMedID = {27754358},
ISSN = {1424-8220},
ABSTRACT = {},
DOI = {10.3390/s16101691}
}

@article{Lange/PRL:22,
  title = {Excitation of an Electric Octupole Transition by Twisted Light},
  author = {Lange, R. and Huntemann, N. and Peshkov, A. A. and Surzhykov, A. and Peik, E.},
  journal = {Phys. Rev. Lett.},
  volume = {129},
  issue = {25},
  pages = {253901},
  numpages = {5},
  year = {2022},
  month = {Dec},
  publisher = {American Physical Society},
  doi = {10.1103/PhysRevLett.129.253901},
  url = {https://link.aps.org/doi/10.1103/PhysRevLett.129.253901}
}

@article{Schulz/PRA:2020,
  title = {Generalized excitation of atomic multipole transitions by twisted light modes},
  author = {Schulz, S. A.-L. and Peshkov, A. A. and M\"uller, R. A. and Lange, R. and Huntemann, N. and Tamm, Chr. and Peik, E. and Surzhykov, A.},
  journal = {Phys. Rev. A},
  volume = {102},
  issue = {1},
  pages = {012812},
  numpages = {10},
  year = {2020},
  month = {Jul},
  publisher = {American Physical Society},
  doi = {10.1103/PhysRevA.102.012812},
  url = {https://link.aps.org/doi/10.1103/PhysRevA.102.012812}
}

@article{Matula/JPB:2013,
doi = {10.1088/0953-4075/46/20/205002},
url = {https://dx.doi.org/10.1088/0953-4075/46/20/205002},
year = {2013},
month = {oct},
publisher = {IOP Publishing},
volume = {46},
number = {20},
pages = {205002},
author = {O Matula and A G Hayrapetyan and V G Serbo and A Surzhykov and S Fritzsche},
title = {Atomic ionization of hydrogen-like ions by twisted photons: angular distribution of emitted electrons},
journal = {J. Phys. B},
}

@book{Auzinsh:2010,
  title={Optically Polarized Atoms: Understanding Light-Atom Interactions},
  author={Auzinsh, Marcis and Budker, Dmitry and Rochester, Simon M},
  year={2010},
  publisher={Oxford University, Oxford}
}

@article{Wense:2020,
  title={The theory of direct laser excitation of nuclear transitions},
  author={von der Wense, Lars and Bilous, Pavlo V and Seiferle, Benedict and Stellmer, Simon and Weitenberg, Johannes and Thirolf, Peter G and P{\'a}lffy, Adriana and Kazakov, Georgy},
  journal={Eur. Phys. J. A},
  volume={56},
  pages={176},
  year={2020},
  publisher={Springer},
  url = {https://doi.org/10.1140/epja/s10050-020-00177-x}
}

@article{Fritzsche/CPC:2019,
  title={A fresh computational approach to atomic structures, processes and cascades},
  author={Stephan Fritzsche},
  journal={Comput. Phys. Commun.},
  volume={240},
  number={1},
  pages={1-14},
  year={2019},
  doi = {10.1016/j.cpc.2019.01.012},
}

@book{arfken2011/book,
  title={Mathematical methods for physicists: a comprehensive guide},
  author={Arfken, George B and Weber, Hans J and Harris, Frank E},
  year={2011},
  publisher={Academic press}
}


@book{Rose:1957,
  title={Elementary Theory of Angular Momentum},
  author={Rose, Morris Edgar},
  year={1957},
  publisher={John Wiley \& Sons, New York}
}
\preprint{}
\title{Topology of optical skyrmion in a resonant atomic medium subject to a  magnetic field}

\author{S.~Ramakrishna}

\email[]{shreyas.ramakrishna@uni-jena.de}
\affiliation{Helmholtz-Institut Jena, D-07743 Jena, Germany}%
\affiliation{GSI Helmholtzzentrum f\"ur Schwerionenforschung GmbH, D-64291 Darmstadt, Germany}
\affiliation{Theoretisch-Physikalisches Institut, Friedrich-Schiller-Universit\"at Jena, D-07743 Jena, Germany}

\author{S.~Fritzsche}
\affiliation{Helmholtz-Institut Jena, D-07743 Jena, Germany}%
\affiliation{GSI Helmholtzzentrum f\"ur Schwerionenforschung GmbH, D-64291 Darmstadt, Germany}
\affiliation{Theoretisch-Physikalisches Institut, Friedrich-Schiller-Universit\"at Jena, D-07743 Jena, Germany}

\date{\today}

\begin{abstract}
Structured light fields with non-uniform polarization texture which wrap the Poincaré sphere an integer number of times are known as optical skyrmions. Their topological invariant, the skyrmion number, is shown to be robust against perturbations as it propagates through complex media. In this letter, we explore this idea in the context of a resonant atomic medium in the presence of a magnetic field. Our results indicate that the magnetic field inclination angle controls whether skyrmion topology survives. While the first-order skyrmion loses boundary compactifiability and its topology at larger field angles, higher-order skyrmions' topology is conserved with the formation of $N$ unit skyrmions across the beam cross section. These results establish a resonant atomic medium as a controllable platform for structured-light topology, with relevance for future metrology, sensing and communications experiments.
\end{abstract}

\newpage
\maketitle
\textit{Introduction}:\label{Sec.Intro}
The concept of skyrmions was proposed by Tony Skyrme in 1961~\cite{Skyrme/RSPA:1961}, originally to describe the topological structure of nucleons. Since then, this concept has travelled to many other fields in physics like magnetic media~\cite{Back/JoP:2020}, spintronics~\cite{rho:2016}, and Bose-Einstein condensates~\cite{AlKhawaja/Nat:2001}. Recently, the idea of skyrmions has been realized in optical domain~\cite{Gao/PRA:2020,Wang/PRA:2026,Amy/LPR:2023}, mainly as a topological mapping between transverse polarization space onto the Poincaré sphere. Optical skyrmions in general exhibit rich polarization texture, which are further classified into Néel and Bloch types~\cite{Gao/PRA:2020}. However, these light fields are characterized by their topological invariant, the skyrmion number $N$. This integer counts the number of times the polarization space wraps around the Poincaré sphere. Even though, the polarization texture of the skyrmions change as it propagates in free space, invariant $N$ remains strictly conserved. 

The feasibility of generation, and characterization of these topological quasiparticles, have attracted much attention with respect to the applications in fields like, metrology, sensing, and optical communications~\cite{Shen/NP:2024}. In the context of optical communications, the topological robustness of optical skyrmion field was demonstrated against atmospheric turbulence~\cite{Peters/SA:2026}. In particular, optical skyrmions were propagated over $250$ m in free space. In this case, the topological invariant $N$ was mostly resilient with fidelity in the range of $86$ to $98\%$. Another work~\cite{Wang/LSA:2024} explored the topological robustness against complex media composed of optical elements. Mainly, this work focused on the implications of complex polarization aberrations on the skyrmion number.

One of the central question is which medium faithfully preserves skyrmion topology. In the light of this question, we here test the robustness of the topology of the optical skyrmions in atomic medium. The resonant atomic medium is fundamentally different than other media: it absorbs light field selectively based on the local polarization and this phenomena leads to optical pumping which can be further tuned by external magnetic field. Thus, it raises a question of whether, and in what form, topology of the optical skyrmions survives propagation through atomic medium. 

To address the above question, we consider the propagation of optical skyrmion through the resonant rubidium atomic medium, in the presence of external constant magnetic field. We track the changes in the population of the atomic states along with the intensity, and polarization of the outgoing optical skyrmion. Specifically, we show that the atomic medium can behave both like topology preserving and destroying medium. For magnetic field aligned close to the propagation axis, and for intermediate angles up to $60\degree$, the atomic medium faithfully transports optical skyrmions of all orders. Beyond this angle, the first-order skyrmion loses its topology as the polarization at the periphery is no longer uniform and thus cannot be compactified onto the Poincaré sphere. Whereas, higher-order optical skyrmions retain uniform polarization across the beam periphery past $60\degree$ but their beam cross section now carries $N$ unit skyrmions. To illustrate our findings, we consider the optical skyrmions to drive electric dipole transition between $5s \, ^2S_{1/2}$ ($F_{g}=1$) $\rightarrow$ $5p \, ^2P_{3/2}$ ($F_{e}=0$) as they propagate through the cold atomic ensemble. These results can open new avenues and guide future experiments involving propagation of optical skyrmions through atomic medium.

\textit{Theory}:
\begin{figure*}
    \centering
    \includegraphics[width=0.85\textwidth]{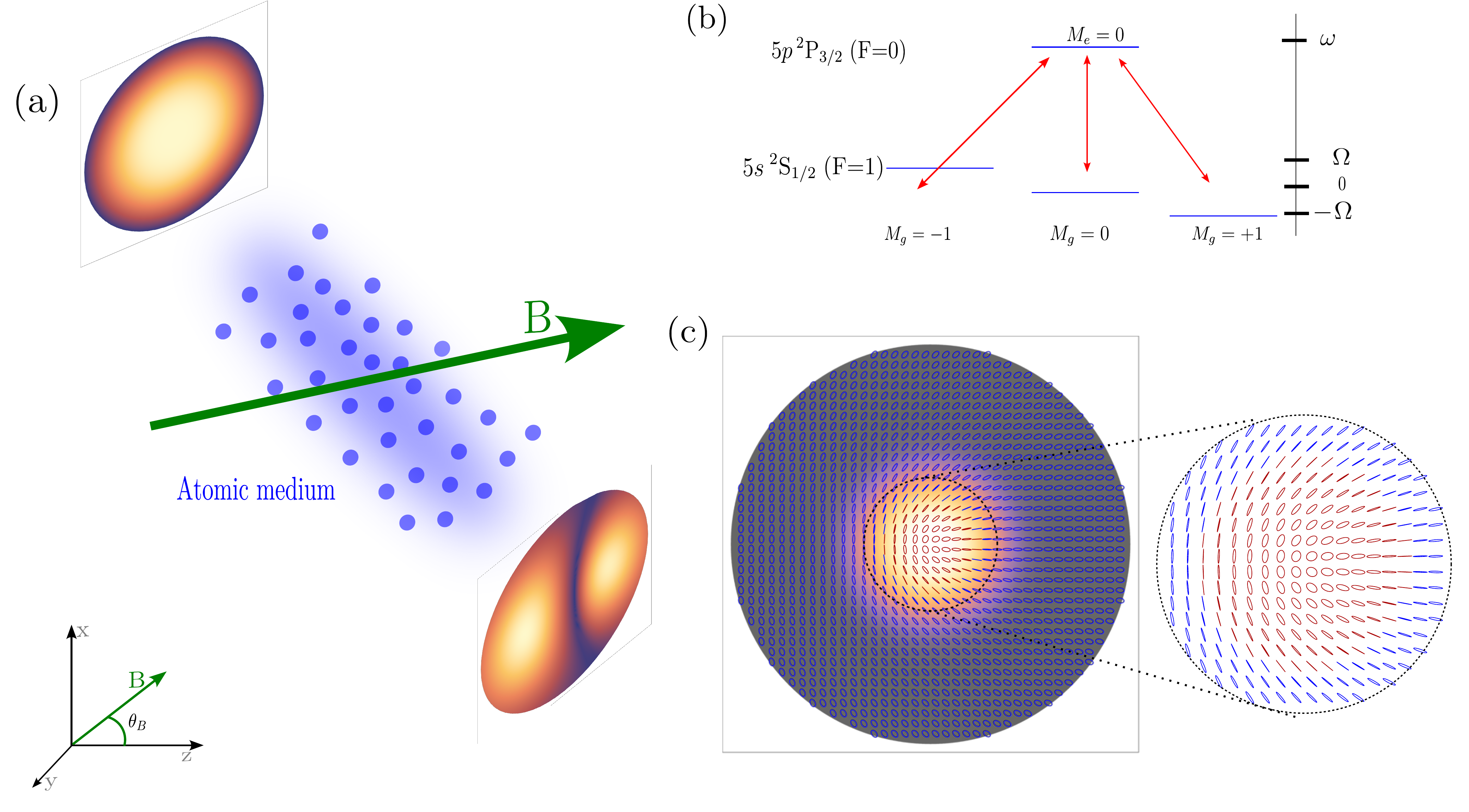}
    \caption{Geometry of the system. An incoming optical skyrmion constructed in the basis of Laguerre-Gaussian modes propagates along the resonant atomic medium, interacting with the rubidium atoms. This atomic medium is subjected to an external magnetic field $\bm{B}$ which is applied at some angle $\theta_{B}$ with respect to $z$ axis and is considered to be the quantization axis of the system. The out coming light after interaction possesses an intensity profile with two asymmetrical lobes separated by a thin dark seam. (b) The incoming optical skyrmions thereby drive an electric dipole transition between $F_{g}=1 \rightarrow F_{e}=0$ hyperfine states. (c) The polarization profile of the incoming optical skyrmion is shown along with the core polarization structure within the beam waist, denoted by dotted circle. }
    \label{fig:first_fig}
\end{figure*}
Let an optical skyrmion field of angular frequency $\omega$ propagate along the $z$ axis, interacting with the rubidium atomic medium. The quantization axis of the system is chosen to be the magnetic field $\bm{B}$ applied at an angle $\theta_{B}$ with respect to the propagation axis. Due to this magnetic field, the states of the atomic target experiences Zeeman shift by corresponding Larmor frequency $\Omega = g_{F}\mu_{B}|\bm{B}|/\hbar$, see Fig \ref{fig:first_fig}.

In our work, we construct the optical skyrmion in the Laguerre-Gaussian basis. In principle, the vector potential of the skyrmion can be written as 
    \begin{equation}
        \bm{A}^{\mathrm{(sk)}}(\bm{r}) =  \frac{1}{\sqrt{2}} \left[ \bm{A}^{\mathrm{(LG)}}_{m_{\ell}=0 \, \lambda = +1}(\bm{r}) - \bm{A}^{\mathrm{(LG)}}_{m_{\ell} \, \lambda = -1}(\bm{r})  \right], \label{eq:skyrmion}
    \end{equation}
where $\bm{A}^{\mathrm{(LG)}}_{m_{\ell}, \, \lambda}(\bm{r})$ describe the vector potential of paraxial Laguerre-Gaussian beam~\cite{Anton/PRA:2023}, whose mathematical expression is given by,
    \begin{align}
        \bm{A}^{\mathrm{(LG)}}_{m_{\ell}, \, \lambda}(\bm{r}) &= A_{o}\sqrt{\frac{2}{\pi w_{o}^{2}|m_{\ell}|!}}\, exp\left(-\frac{r^{2}}{w^{2}_{o}}\right)\,\left(\frac{r \sqrt{2}}{w_{o}}\right)^{|m_{\ell}|}\\ \nonumber
    & \times exp(i m_{\ell}\phi_{r}).
    \end{align}
Here, $A_{o}$ is the amplitude which is set by the choice of power $P$, $w_{o}$ is the beam waist, and $m_{\ell}$ is the projection of orbital angular momentum. In this construction of optical skyrmion, the value of $m_{\ell}$ sets the topological invariant number $N$, and this can be calculated using the well-known integral~\cite{Amy/LPR:2023}
\begin{align}
  n(R) &= \frac{1}{4\pi} \int_{0}^{R} \! dr \int_{0}^{2\pi} \! d\phi \;\boldsymbol{S} \cdot \left( \partial_r \boldsymbol{S} \times \partial_\phi \boldsymbol{S} \right),\\ \nonumber
  & N = \lim_{R \to \infty} n(R),
  \label{eq:skyr}
\end{align}
where $\bm{S}$ denotes the normalized stokes vector. Thus, the construction with $m_{\ell} = 1$ leads to optical skyrmion with topological invariant of $N = 1$. Note that, the integral evaluates to integer only when the radius tends to infinity~\cite{Peters/AdP:2026}. However, for practical reasons we consider a finite-region with dimensions of $R = w_{o}$ and $R = 3w_{o}$. Under these circumstances, then we obtain $n(w_{o}) = 0.667$, and $n(3w_{o}) = 0.947$.

This optical skyrmion as it propagates along the atomic medium, will drive electric dipole transition between $5s \, ^2S_{1/2}$ ($F_{g}=1$) $\rightarrow$ $5p \, ^2P_{3/2}$ ($F_{e}=0$) atomic states of rubidium. This interaction can be quantified with the help of first-order transition amplitude~\cite{johnson:2007} (see Supplemental for further information).
\begin{align}
V_{eg} =  \frac{1}{\alpha} \, \left\langle \alpha_{e}F_{e}M_{e} \left \vert \sum_{q} \bm{\alpha}_{q} \cdot \bm{A}(\bm{r}_{q})\right \vert \alpha_{g} F_{g} M_{g} \right \rangle,
\end{align}
where $\alpha$ is the fine structure constant, $M$ is the projection of $F$ on the quantization axis, $\alpha_{g,e}$ are all other required quantum numbers, and $q$ sums over all atomic electrons and $\bm{\alpha}_{q}$ is the vector of Dirac matrices for the qth particle. The term $\bm{A}(\bm{r})$ represents the vector potential of the applied light field.

To track the dynamics of the atomic states following the interaction with optical skyrmion, we solve the Liouville-von Neumann equation~\cite{blum:2012}, given by
\begin{equation}
    \frac{d}{dt}\hat{\rho}(t) = -\frac{i}{\hbar}[\hat{H}(t),\hat{\rho}(t)] + \hat{R}(t),
\end{equation} 
where density operator $\hat{\rho}(t)$ represents the atomic state, $\hat{H}(t)$ refers to the total Hamiltonian of the system, encompassing the interaction between atom and external fields, and the relaxation processes are taken into account phenomenologically via $\hat{R}(t)$. In the present work, we consider the atomic medium to be composed of cold atoms and such neglect any thermal motion, and transit time decay. This assumption makes the relaxation operator to mainly characterize the spontaneous decay of the excited state~\cite{Tremblay/PRA:1990,Ramakrishna/PRA:2024} and the subsequent repopulation of the atomic ground states.

In order to monitor the changes in the properties of the transmitted light field, such as the intensity, polarization and finally skyrmion number, we solve the Maxwell's wave equation. To simplify the calculation, we here assume the length of the atomic medium to be well below the Rayleigh range. This allows us to only consider the changes in the property of the light along the propagation direction which can be written as
 \begin{equation}
    \frac{d\bm{A}(r)}{dz} = \frac{-i N_{a}}{2 \epsilon_{o} c \omega} \sum_{eg} \rho_{ge} d_{eg}(r).
    \end{equation}
In the above equation, the coherence $\rho_{ge}$ is obtained from solving the Liouville-von Neumann equation under steady state condition, $d_{eg}$ is the Coulomb gauge dipole moment, and $N_{a}$ is atomic density.  

Thus, we solve the wave equation using Heun's predictor-corrector method over the length of the medium with a step size of $5\, \mu$m. Moreover, at each step we solve the Liouville-von Neumann equation under steady-state condition to obtain the respective atomic coherence. Specifically, each slice of atoms in the direction of propagation of optical skyrmion have equal ground state population. While, the atoms located in the $z=0$ plane interact with pure optical skyrmion, the atoms in the subsequent planes will interact with modified optical skyrmion.

\textit{Results:}
\begin{figure*}
    \centering
    \includegraphics[width=0.95\textwidth]{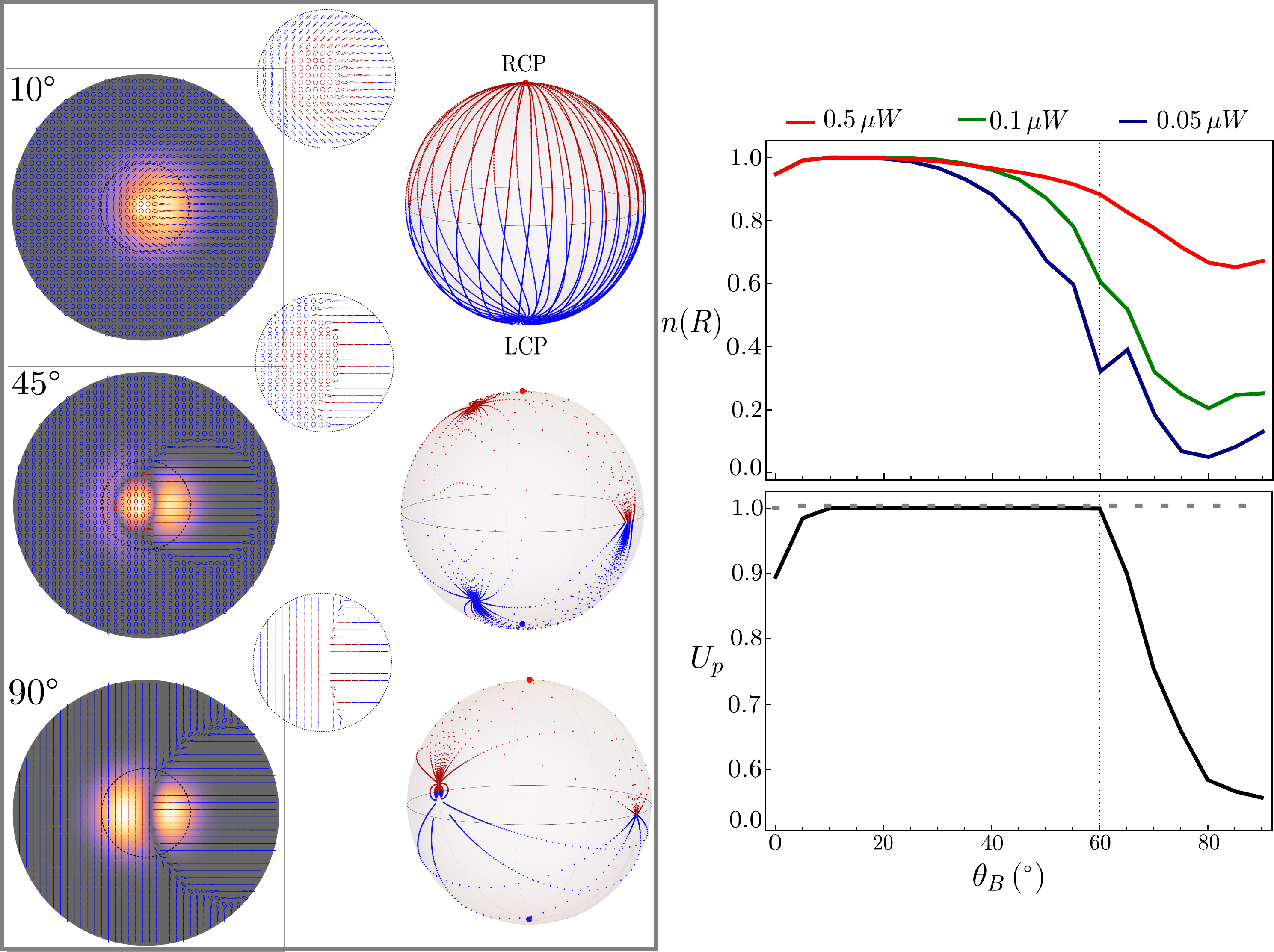}
    \caption{Polarization profile and the corresponding Poincaré spheres. The first column depicts the polarization texture of the optical skyrmion after it has exited the atomic medium with the radius of finite aperture equal to $R = 3w_{o}$. The dotted circle in these plots represents the beam waist $w_{o} = 300\mu$m and the local polarization within this region is shown in the inlet. The second column shows the corresponding Poincare spheres. The rows corresponds to three cases of magnetic field alignment equal to $10\degree, 45\degree$, and $90\degree$. The top panel of the last column depicts the variation in $n(R)$ as a function of inclination angle. In the bottom panel, we show the variation of uniformity parameter $U_{p}$ with respect to inclination angle, solid line for first-order and dashed line for higher-order optical skyrmion. The rest of the parameters used to obtain these plots are as mentioned in the main text.  }
    \label{fig:second_fig}
\end{figure*}
We now show how the atomic media can act both like topology preserving and destroying medium. To demonstrate this we consider the propagation of optical skyrmion with power $P = 0.05\, \mu$W and a beam waist of $300\, \mu$m through resonant rubidium atomic medium of length $L = 1$ mm and density of $N_{a} = 5 \times 10^{16}$ m$^{-3}$. This atomic medium will be exposed to an external constant magnetic field of strength $|\bm{B}| = 300$ mG. In Fig.~\ref{fig:second_fig}, we show the variation in the finite-aperture skyrmion number $n(3w_{o})$ and uniformity parameter $U_{p}$ as the inclination angle of the magnetic field $\theta_{B}$ is varied. For illustration purposes, we discuss in detail the changes in the beam profile for first-order optical skyrmion. For instance, we present polarization profile along with the Poincaré sphere mapping for three different magnetic field angles $\theta_{B} = 10\degree, 45\degree, 90\degree$. Later, this discussion forms the basis for the propagation of higher-order optical skyrmions through atomic medium.

In the beginning, we observe slight increase in the finite-aperture skyrmion number. For instance, $n(3w_{o})$ reaches a maximum value of $0.9998$ when the magnetic field is aligned at an angle of $\theta_{B} \approx 10\degree$. Of course, this change in $n(R)$ is accompanied with modifications in both intensity and polarization profile of the optical skyrmion. Indeed, these changes are the result of interaction between the atomic medium and optical skyrmion. In order to understand these effects, we look at the interaction happening within the beam waist. This region of interest is marked by dotted circle on the beam cross section, see Fig.~\ref{fig:second_fig}. The intensity profile of the skyrmion suffers from asymmetrical absorption from the atomic medium. In particular, the atoms located near the center and to the right side absorbs least amount of the light. Especially, the atoms nearby center undergo optical pumping and most of the population ends up in magnetic sublevel $|M_{g}=0\rangle$ and $|M_{g}=+1\rangle$, since this geometry favors dominant atomic transition from $M_{g}=-1 \rightarrow M_{e} = 0$ and relatively weaker $M_{g}=0 \rightarrow M_{e} = 0$. Consequently, as the system reaches steady-state condition, the atoms located surrounding the center region become transparent to right circularly polarized light. As a result, the local state of polarization stays pinned on $\lambda = +1$. 

By contrast, toward the outer boundary of the beam cross section, the state of polarization transforms further towards left-circular than in the initial field. In principle, the atoms in this location, show affinity towards transitions from all the ground sublevels to excited state. However, the strengths of these transitions varies with the $M_{g} = +1 \rightarrow M_{e} = 0$ dominating others. Thus, the steady-state atomic system absorbs less $\lambda=-1$ component from the propagating optical skyrmion as the population of sublevel $M_{g} = +1$ depletes. This phenomena causes the local polarization to turn more towards left circular. Consequently, we see more coverage of the south pole of the Poincaré sphere, as shown in Fig~\ref{fig:second_fig}. As a result, the transverse plane of polarization almost completely covers the Poincaré sphere. Further we also note that for smaller $\theta_{B}$ angles, the resonant atomic medium sharpens the polarization texture of the propagating optical skyrmion.    
 
As we increase the magnetic field inclination angle, to say $\theta_{B} = 45\degree$, we observe increase in the absorption of the light by the atomic medium. This creates visible changes in the intensity profile of the propagating optical skyrmion. Specifically, there appears two lobes separated by a thin dark seam and each of these lobes feature distinct local polarization states. To be specific, the right hand side of the beam cross section collapses entirely to horizontal polarized state and the left hand side to elliptical. As explained earlier, this phenomena is a result of optical pumping. For instance, the atoms present on the right hand side of the beam cross section at the steady state end up in $M_{g} = 0$ sublevel. So, the atoms become transparent to horizontal component of polarization. These changes are also reflected in the Poincaré sphere, where the bulk of the polarization states lie on three points: while the two localized points near the north pole and equator are due to the bright spot, the one near the south pole can be mapped to the low intensity external region. Finally, this scenario yields finite-aperture skyrmion number of $\approx 0.8$. 

Further increase in the inclination angle of the magnetic field will see rapid decay in the calculated finite-aperture skyrmion number. In particular, for transverse magnetic field alignment, the lowest value of $n(R) \approx 0.1$ is obtained. Even though, the intensity profile still depicts two major bright spots separated by a thin dark seam similar to previous case, these two spots feature two orthogonal states of polarization. For this geometry, the atoms located on the right hand side of the beam cross section, undergoes optical pumping to fill the $M_{g} = 0$ sublevel. Thus as the steady-state condition is reached the horizontal component passes through the atoms. Similarly, on the opposite side, we see the atoms become transparent to vertical state of polarization with maximum population of the atomic ground state now shifted to $M_{g} = \pm 1$ sublevel. 

Furthermore, both $\theta_{B} = 45\degree$ and $90\degree$ exhibits loss of the circular state of polarization at the center of the beam, see Fig.~\ref{fig:second_fig}. Thus, the convergence of the longitude lines shifts away from the North pole on the Poincaré sphere. While the convergence point shifts to a elliptical region for $\theta_{B} = 45\degree$, for pure transverse field this convergence point shifts further and finally gets pinned on to the equator. However, it is interesting to point out that the local topological defect, $C$ point singularity now rests in the dark seam, for both the cases. Finally, we note that the bulk of the points on the Poincaré sphere map onto the two bright spots and the residual coverage of the Poincaré sphere stems from the thin dark seam separating the two bright lobes. Since the residual coverage of the Poincaré sphere is concentrated in this thin, low-intensity seam, where the polarization varies rapidly, the surface integral captures it only partially, which explains the low values of $n(R)$. Whether these values retain topological significance is discussed below.

In the context of the optical skyrmions, the topological significance of the calculated value of $n(R)$ rests on whether the field in consideration can be compactified onto the Poincaré sphere. This process of compactification demands the light field to collapse to a single state of polarization on the boundary. In our construction it is left circularly polarized state. However, the uniformity of the boundary state is rather important than its specific state of polarization. Thus, the light field can be compactified leading to the coverage of the Poincaré sphere integer number of times. In particular, atmospheric turbulence or complex optical elements, leaves the beam periphery essentially unchanged~\cite{Peters/SA:2026,Wang/LSA:2024}. However, a resonant atomic medium in the presence of magnetic field, in contrast, can modify the polarization at the boundary. We notice this ability of the atoms to modify the uniformity on the periphery depends on two factors: magnetic field inclination angle $\theta_{B}$ and the order of the optical skyrmions. 

When dealing with finite-aperture optical skyrmions, the uniformity is rather approximation and to quantify this, we introduce a parameter $U_{p}$ (see details in the Supplemental file). We define $U_{p}$ as norm of the azimuthally averaged (normalized) Stokes vector over the circle of radius $R=3w_{o}$. For a perfect optical skyrmion, this quantity will be equal to $1$, but in our finite-aperture picture, it evaluates to $0.895$ at the input. Fig~\ref{fig:second_fig}, shows the variation in uniformity parameter as a function of the magnetic field alignment angle $\theta_{B}$ for optical skyrmions of order $N = 1, 2,$ and $3$. For $N = 1$, we notice that the value of $U_{p}$ remains close to $1$ up to $\theta_{B} = 60\degree$ before decreasing steeply (solid black-line). Thus, within this range the atomic medium faithfully transports the first-order optical skyrmion. However, beyond this angle, the light field which exits the atomic medium will not have uniform state of polarization on the boundary. In particular, the state of polarization at the far end of the beam is either vertical or horizontally polarized. Therefore, beyond $60\degree$, the transmitted light field can no longer be compactified onto the Poincaré sphere. Thus $n(R)$ past $60\degree$ for first-order skyrmion loses its topological significance and it simply measures the coverage of the Poincaré sphere by the polarization profile.
\begin{figure}
    \centering
    \includegraphics[width=0.45\textwidth]{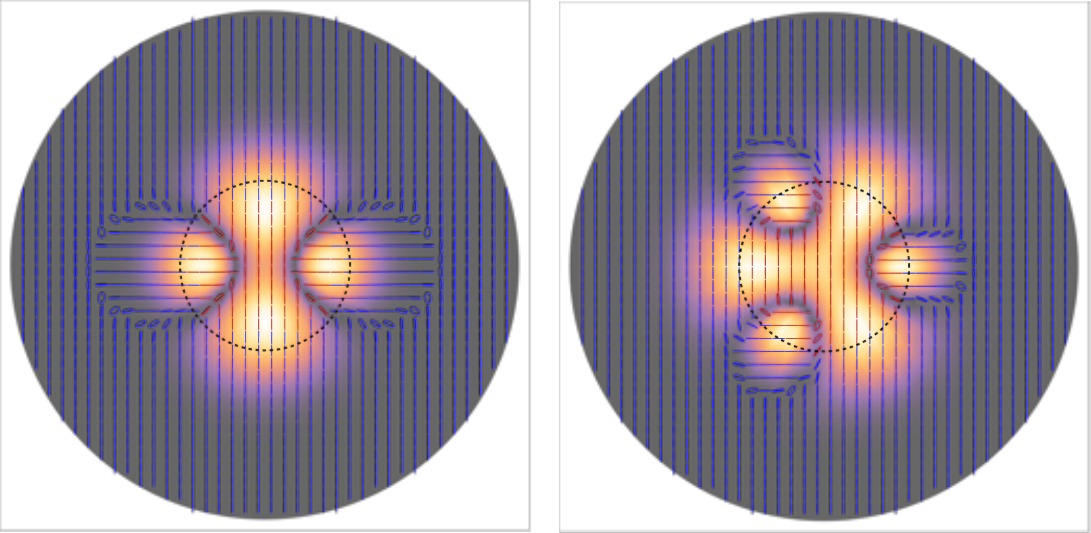}
    \caption{Beam profiles for higher-order optical skyrmions. The beam profile of the optical skyrmions with $N = 2$ (left) and $3$ (right) after propagating through the atomic medium in the presence of transverse magnetic field displays $N$ distinct islands with horizontal polarization. Around these islands, the phase of $S_{2}+i S_{3}$ winds integer number of times. }
    \label{fig:third_fig}
\end{figure}
Within the considered aperture of $R = 3w_{o}$, we notice the higher-order optical skyrmions have $U_{p}$ close to $1$ for all inclination angles, see Fig.~\ref{fig:second_fig} (grey dashed-line). Their topology is therefore well-defined, although the corresponding beam profile undergoes substantial modification by atoms, see Fig.~\ref{fig:third_fig}. Especially, past $\theta_{B} = 60\degree$, the light field exiting the atomic medium develops $N$ number of islands which features horizontal state of polarization within a vertically polarized background. However, we notice these islands carry around them low intensity collar where the polarization sweeps through all the states. Since the polarization wrapping is concentrated in these low-intensity collars, the surface integral for n(R) does not converge to an integer value. We therefore determine the topological charge from the winding of the phase of $S_{2}+i S_{3}$ along closed loops enclosing each island. This approach follows the theoretical method laid out in previous publication~\cite{Amy/LPR:2023} and helps us in calculating the relative phase between horizontal and vertical field components. Our calculation reveal that each of these islands carry a winding number of $+1$, and the total charge equals the order $N$ of the incoming optical skyrmion. Thus, the atomic medium transforms higher-order optical skyrmions into a \textit{multi-skyrmion} composed of $N$ spatially separated unit skyrmions within the beam cross-section. As a consequence, the topology of the higher-order optical skyrmions is conserved as they propagate via atomic medium.

As a next step, we discuss the effects of the optical power and magnetic field strength on the topology of the optical skyrmion. To understand the influence of the optical power on the topology, we consider the case of a first-order optical skyrmion propagating through the atomic medium. Specifically, we notice that the value of $n(R)$ increases with optical power. However, this does not change the fact that the topology of the first-order skyrmion is lost past $60\degree$. This is because the uniformity parameter does not change its behavior as the optical power is varied. For instance, the value of $n(R)$ increases to $\approx 0.6$ at $\theta_{B} = 90\degree$ with optical power raised to $0.5\, \mu$W. This behavior is mainly because the transmitted light now has suffered little deformation and the polarization wrapping is now located in the bright region, thus making it easy to calculate $n(R)$ from the surface integral. Moreover, we also note that beyond this value of optical power, atoms do not modify the optical skyrmion; rather, the medium undergoes optical bleaching. Furthermore, our preliminary calculations show no changes in the trend of the uniformity parameter with respect to magnetic field strength as well. Therefore, the magnetic field alignment along with the order of the optical skyrmion dictates the survival of topology.

\textit{Conclusions:}\label{sec:summary}
In this work, we explored the propagation of optical skyrmions through a resonant atomic medium in the presence of a constant magnetic field. Our results indicate that the atoms act both as a topology-preserving and topology-destroying medium. Mainly, this behavior depends on the inclination angle and the order of the optical skyrmion. For smaller and intermediate angles, up to $\theta_{B} = 60\degree$, we report faithful transport of the optical skyrmion through the atomic medium for all orders. To be precise, within this regime, the atomic medium sharpens the polarization structure of the light, leading to a slight increase in the finite-aperture skyrmion number. However, as we increase the magnetic-field alignment angle beyond $\theta_{B} = 60\degree$, we observe that the topology of the first-order skyrmion is lost. Importantly, at these larger angles, the light field's state of polarization at the periphery is no longer uniform. This does not allow one to compactify the transverse polarization onto the Poincaré sphere. Thus, the topology of the first-order optical skyrmion is lost. In contrast, the topology of higher-order optical skyrmions is conserved, but their beam cross section now carries $N$ unit skyrmions.

Our theoretical model relied on several assumptions: a cold atomic ensemble without thermal motion or ground-state relaxation, a one-dimensional magnetic field, and propagation of the light field dealt with in one dimension along the resonant atomic medium. The analysis of this propagation through warm atomic vapors—with the consideration of Doppler broadening, detuned light–atom interaction, and other kinds of skyrmions such as bimerons—will be the subject of future work.


\textit{Acknowledgments:}
We acknowledge support from the Research School of Advanced Photon Science of the Helmholtz Institute Jena.



\bibliography{Bibliography}

\end{document}